\documentclass[
  aps,
  prl,
  reprint,
  superscriptaddress,
  amsmath,
  amssymb,
  floatfix
]
  {revtex4-2}

\usepackage{graphicx}
\usepackage{xcolor}
\usepackage{stmaryrd}   
\usepackage{mathtools}  
\usepackage[colorlinks=true,allcolors=blue!45!black]{hyperref}

\let\originalsslash\sslash
\renewcommand{\sslash}{\mathord{\originalsslash}}

\usepackage{tikz}
\usetikzlibrary{
  cd
}
\tikzcdset{
  arrow style=tikz,
  diagrams={
    cramped,
    baseline=
    {([yshift=-2pt]current bounding box.center)},
    >={
      Computer Modern Rightarrow[
        length=4pt, width=4pt
      ]
    },
    hook/.style={
      {Hooks[right, length=2pt, width=8pt]}->
    },
    hook'/.style={
      {Hooks[left, length=2pt, width=8pt]}->
    },
    shorten=0pt,
  }
}

\newcommand{\inlinetikzcd}[1]
{\begin{tikzcd}[sep=small, ampersand replacement=\&]#1\end{tikzcd}}

\newcommand{\dd}{\mathrm{d}}
\newcommand{\Map}{\mathrm{Map}}
\newcommand{\Cyc}{\mathrm{Cyc}}
\newcommand{\SmlCyc}{\mathrm{SmlCyc}}
\newcommand{\MinCyc}{\mathrm{MinCyc}}
\newcommand{\mMinCyc}{\mathrm{mMinCyc}}
\newcommand{\lie}{\mathfrak{l}}
\newcommand{\bor}{\mathfrak{bor}}
\newcommand{\IIA}{\mathrm{IIA}}
\newcommand{\mIIA}{\mathrm{mIIA}}
\newcommand{\cA}{\mathcal{A}}
\newcommand{\BU}{B\mathrm{U}}
\newcommand{\BUone}{B\mathrm{U}(1)}
\newcommand{\Z}{\mathbb{Z}}
\newcommand{\R}{\mathbb{R}}
\definecolor{massive}{rgb}{0.62,0.10,0.10}
\newcommand{\mass}[1]{{\color{massive}#1}}  

\begin{document}

\setlength{\abovedisplayskip}{3.5pt}
\setlength{\belowdisplayskip}{3.5pt}
\setlength{\abovedisplayshortskip}{-5pt}
\setlength{\belowdisplayshortskip}{3pt}

\title
{Flux Quantization of the Complete Massive Type IIA Hierarchy from M-Theory}

\author{Nikita Golub}
\email{ng3733@nyu.edu}
\affiliation{Mathematics Program and Center for Quantum and Topological Systems (CQTS), New York University Abu Dhabi, UAE}

\author{Hisham Sati}
\email{hsati@nyu.edu}
\affiliation{Mathematics Program and Center for Quantum and Topological Systems (CQTS), New York University Abu Dhabi, UAE}
\affiliation{The Courant Institute of Mathematical Sciences, New York University, New York, USA}

\author{Urs Schreiber}
\email{us13@nyu.edu}
\affiliation{Mathematics Program and Center for Quantum and Topological Systems (CQTS), New York University Abu Dhabi, UAE}

\date{\today}

\begin{abstract}
Type IIA brane charges are widely held to be quantized in twisted K-theory, which, however, misses the string and dual-dilaton charges and the infinite Borcherds hierarchy of higher fluxes and generalized symmetries. We show that reducing cohomotopically flux-quantized 11D supergravity on a minimal family of small M-circles yields a nonabelian cohomology theory whose rational structure is exactly the IIA Borcherds hierarchy, with a natural massive deformation. It is a cobordism theory of D6-branes/KK-monopoles that refines twisted K-theory and agrees with it on rational D-brane charges.
\end{abstract}

\maketitle

\textit{Introduction.}---Dirac's insight that magnetic charge must be quantized~\cite{Dirac:1931} is the archetype of a general principle: the local field equations of a (higher) gauge theory do not determine its global field content. A \emph{global completion} requires the choice of a flux quantization law, which fixes the admissible topological charges of sources, the large gauge transformations, and thereby the nonperturbative sectors of the theory~\cite{Alvarez:1985,Freed:2002,SS:FluxQuantization,SS:HigherGauge}. For type IIA string theory, the celebrated proposal---we call it \emph{Hypothesis K}---is that D-brane charges and RR fluxes are quantized in twisted K-theory~\cite{MinasianMoore:1997,Witten:1998,FreedWitten:1999,MooreWitten:2000,FreedHopkins:2000,BouwknegtMathai:2000}.

Strikingly, however, Hypothesis K does not quantize the charge of the string itself. The fundamental string (NS1-brane) sources the 7-form flux $H_7$, electromagnetically dual to $H_3$, whose Bianchi identity (wedge products implied)
\begin{equation}
  \label{eq:H7}
  \dd H_7 \,=\, \tfrac{1}{2}F_4F_4 - F_2F_6
\end{equation}
is nonlinear~\cite{Ortin:2015}. This omission is structural: no abelian generalized cohomology theory, such as K-theory, can quantize fluxes obeying nonlinear Bianchi identities~\cite[Prop.~2.2]{GSS:KfromM}. Beyond $H_7$, type IIA features the dual-dilaton flux $H_9$ and, in fact, an infinite tower of higher fluxes governed by the type IIA \emph{Borcherds superalgebra}~\cite{HJP:2002,GreitzHowe:2011,HJL:2012,HowePalmkvist:2015}, whose higher stages have lacked a clear physical role. The Romans mass $F_0$ of massive IIA~\cite{Romans:1986} deforms this entire tower~\cite{Lavrinenko:1999}. Finally, under M/IIA duality~\cite{Witten:1995,Townsend:1996} the D2-brane flux $F_6$ and the string flux $H_7$ unify into the electric C-field flux $G_7$, so a quantization law that captures one but not the other cannot lift to M-theory.

Here we report a flux quantization law for (massive) type IIA that
(i)~is derived, in the massless sector, from the cohomotopical global completion of 11D supergravity by reduction on topologically small M-circles;
(ii)~quantizes \emph{all} fluxes of the massive IIA Borcherds hierarchy, RR and NS alike, and with them the string charge, the dual-dilaton charge, and the Romans mass;
(iii)~recovers twisted K-theory as its abelian approximation, with Chern character reproducing exactly the standard formula for RR charges; and
(iv)~is equivalently a cobordism theory of D6-branes/KK-monopoles.
Details and proofs are given in Refs.~\cite{GSS:KfromM,GSS:Borcherds}.

\textit{Flux quantization.}---A flux quantization law is encoded by a classifying space $\cA$~\cite{FSS:CharacterMap,SS:FluxQuantization,SS:HigherGauge}: the charges on a spatial Cauchy surface $X^d$ are the homotopy classes of maps $\inlinetikzcd{\chi: X^d \ar[r] \& \cA}$, forming the nonabelian cohomology set $\pi_0\Map(X^d,\cA)$. For Dirac's monopoles, $\cA = \BUone$ and $\pi_0\Map(X^3,\BUone)\simeq H^2(X^3;\Z)$. The rational shadow of $\cA$ determines which flux densities exist and which Bianchi (Gauss) laws they obey: the real homotopy groups of the loop space $\Omega\cA$ carry the higher Whitehead brackets of $\cA$, forming an $L_\infty$-algebra $\lie\cA$ (dual to the minimal Sullivan model of $\cA$~\cite{FHT:2000}), and the admissible flux densities $F$ are the closed (Maurer--Cartan) $\lie\cA$-valued differential forms $\Omega^1_{\mathrm{cl}}(X^d;\lie\cA)$~\cite{FSS:CharacterMap,SS:PhaseSpace}:
\begin{equation}
  \label{eq:dictionary}
  \underbrace{F}_{\mathclap{\text{flux densities}}}
  \;\longmapsto\;
  \underbrace{[F] \,=\, \chi\otimes\R}_{\text{total fluxes}}
  \;\longmapsfrom\;
  \underbrace{\chi}_{\mathclap{\text{charges}}}\;.
\end{equation}
When $\lie\cA$ is a dg-Lie algebra with basis $(t_a)$, closure of $F = \sum_a F^a t_a$ is the familiar Maurer--Cartan equation $\dd F = \tfrac{1}{2}[F,F]$: the Whitehead brackets of $\cA$ are literally the coefficients of the Bianchi identities. For example, rank-0 twisted K-theory, $\cA = \BU\sslash\BUone$, yields $F_2, H_3, F_4, F_6, F_8,\ldots$ with $\dd F_{2k+2} = H_3F_{2k}$---the RR Bianchi identities, but no $H_7$. Moreover, the higher homotopy groups $\pi_{k\geq 1}\Map(X^d,\cA)$ encode large gauge transformations and their higher analogs, hence higher global symmetries~\cite{GKSW:2015,SS:HigherGauge,AKL:2026,PerezLona:2026}; these probe $\cA$ even beyond degree $d$.

\textit{From M-theory.}---In 11D, the C-field fluxes obey $\dd G_4 = 0$ and $\dd G_7 = \tfrac12 G_4G_4$, which is the Maurer--Cartan equation for the Whitehead algebra $\lie S^4$ of the 4-sphere. Their minimal admissible quantization law, $\cA = S^4$, is \emph{Hypothesis H}~\cite{Sati:2018,FSS:2020,FSS:2021,SS:MF}: M-brane charges are quantized in 4-Cohomotopy, which captures the M5-brane charge in $\pi_4(S^4)\simeq\Z$ jointly with the M2-brane (Page) charge in $\pi_7(S^4)\simeq\Z\oplus\Z_{/12}$. Under reduction on an M-circle bundle $\inlinetikzcd{X^{10} \ar[r] \& X^9}$, charges are classified by the cyclic loop space
\begin{equation}
  \label{eq:Cyc}
  \Cyc\,\cA \,:=\, \Map(S^1,\cA)\sslash S^1
\end{equation}
(the homotopy quotient by rigid loop rotation): charges on $X^{10}$ correspond to maps $X^9\to\Cyc\,\cA$ that remember the Chern class of the circle bundle~\cite{BSS:2019,SS:CycOrbifolds}, \cite[Prop.~2.4]{GSS:KfromM}. Intuitively, each M-circle fiber is mapped to a loop in $\cA$, and the 10D charges record the family of these loops up to rotation. For $\cA = S^4$ this yields precisely $F_2, H_3, F_4, F_6, H_7$ with their correct Bianchi identities, including Eq.~(\ref{eq:H7})~\cite{FSS:2017,GS:2026}---but not the D0-brane flux $F_8$, which has no plain 11D origin.

\begin{figure}[t]
  \centering
\begin{tikzpicture}
  \node[anchor=south west,inner sep=0] (img) at (0,0)
    {\includegraphics[width=8.6cm]
      {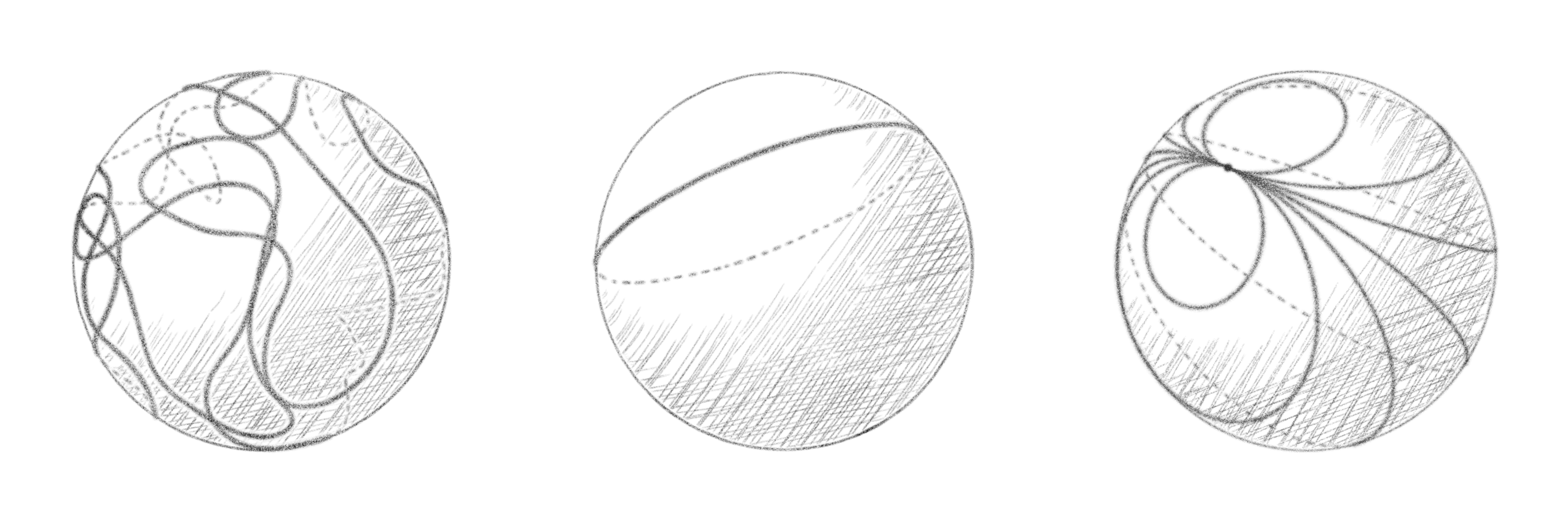}};
  \begin{scope}[x={(img.south east)},y={(img.north west)}]
    \node (a) at (0.163,-0.07) {\small $\Cyc\,S^4$};
    \node (b) at (0.500,-0.07) {\small $\SmlCyc\,S^4$};
    \node (c) at (0.835,-0.07) {\small $\MinCyc\,S^4$};
    \draw[{Hooks[left]}-{Stealth[length=4pt]}, thin] (b.west) -- (a.east);
    \draw[{Hooks[left]}-{Stealth[length=4pt]}, thin] (c.west) -- (b.east);
  \end{scope}
\end{tikzpicture}
  \caption{Images of the M-circle fiber in the classifying space $S^4$ of M-brane charges (from Ref.~\cite{GSS:Borcherds}). Left: a generic loop, a point of the cyclification $\Cyc\,S^4$. Middle: a round circle, a point of the small cyclification $\SmlCyc\,S^4$~\cite{GSS:KfromM}. Right: the minimal family $\MinCyc\,S^4$ of round circles through a common point with a common tangent, sweeping out $S^4$ once. Degenerate circles enter as orbifold points $\ast\sslash S^1\simeq BS^1$ (not shown).}
  \label{fig:circles}
\end{figure}

In Ref.~\cite{GSS:KfromM} we found that the missing flux appears once the M-circle is required to be \emph{small} in a topological sense: bounding the variation (Dirichlet energy) of the loops in $S^4$ selects, as the first nontrivial stage of the Morse--Bott filtration~\cite{Ziller:1977,Klingenberg:1978}, the loops that ``have no wiggles and wind at most once''---the round circles in $S^4$, including degenerate ones (Fig.~\ref{fig:circles}). Charges factoring through this \emph{small cyclification} $\SmlCyc\,S^4\subset\Cyc\,S^4$ exhibit all RR fluxes of massless IIA, $F_8$ included, along with $H_3$ and $H_7$; the D0-brane charges arise as the choices of such factorizations, which are obstructed precisely by the D0-brane tadpole $[H_3F_6]$~\cite[Thm.~3.8, Prop.~3.10]{GSS:KfromM}. Moreover, there is a comparison map $\Phi$ to twisted K-theory that preserves NS5-brane charge but doubles D6- and D4-brane charges, the factor of 2 being forced by a universal $\Z_{/2}$ obstruction~\cite[Thm.~3.17]{GSS:KfromM}; in the untwisted sector considered by Diaconescu, Moore, and Witten~\cite{DMW:2000,DMW:2003}, a shift by the Bott generator turns $\Phi$ into a natural refinement of their K-theory lift~\cite[Thm.~3.22]{GSS:KfromM}. Still, $\SmlCyc\,S^4$ misses the dual-dilaton flux $H_9$.

\textit{Minimal circle reduction.}---We now require the variation of the circle images across IIA space to be small as well: we keep only a \emph{minimal} family of round circles that still reduces M5-brane charge to NS5-brane charge, i.e., that sweeps out $S^4$ exactly once. Explicitly~\cite[Def.~2.7]{GSS:Borcherds}, with $\sigma\in\R/\Z$ the M-circle coordinate, $\theta := 2\pi(\sigma+\sigma_0)$ for a rotation parameter $\sigma_0\in\R/\Z$, and $s\in\R^3$, take the round circles
\begin{equation}
  \label{eq:family}
  \sigma \,\mapsto\, \frac{\big(\sqrt{1+|s|^2}\,\sin\theta,\; s\,(1-\cos\theta),\; |s|^2+\cos\theta\big)}{1+|s|^2}
\end{equation}
in $S^4\subset\R^5$, which all pass through the north pole with a common tangent and shrink to it as $|s|\to\infty$ (Fig.~\ref{fig:circles}, right); up to homotopy, such a family is unique~\cite[Lem.~2.8]{GSS:Borcherds}. The homotopy quotient of this family by rotations, the \emph{minimal cyclification} $\MinCyc\,S^4\subset\SmlCyc\,S^4$, has a transparent homotopy type: the nondegenerate circles, on which rotations act freely, contribute $\R^3$; the single degenerate circle retains its rotation symmetry and contributes the orbifold point $\ast\sslash S^1\simeq BS^1$; and the two are glued at infinity:
\begin{equation}
  \label{eq:wedge}
  \MinCyc\,S^4
    \,\simeq\,
  B S^1\vee S^3 .
\end{equation}
Physically, $BS^1\simeq\mathbb{CP}^\infty$ classifies the M-circle bundle and carries the D6-brane charge ($F_2$), while $S^3$ carries the NS5-brane charge ($H_3$).

The Whitehead algebra of a wedge sum such as Eq.~(\ref{eq:wedge}) is the free product of those of its summands. With $\lie BS^1$ spanned by an element $\phi_1$ of degree~1 with $[\phi_1,\phi_1] = 0$, and $\lie S^3$ by an element $\eta_2$ of degree~2, this yields our first result:

\emph{Result 1}~\cite[Thm.~3.1]{GSS:Borcherds}. The Whitehead $L_\infty$-algebra of the minimal cyclification is the positive type IIA Borcherds algebra
\begin{equation}
  \label{eq:result1}
  \lie(\MinCyc\,S^4) \,\simeq\, \bor^+_{\IIA}
  \,:=\, \mathrm{Lie}\langle\phi_1,\eta_2\rangle\big/\big([\phi_1,\phi_1]\big),
\end{equation}
the free graded Lie algebra on $\phi_1$ and $\eta_2$ subject only to $[\phi_1,\phi_1]=0$. This is the positive part of the Borcherds superalgebra of Refs.~\cite{HJP:2002,GreitzHowe:2011,HJL:2012}, graded by form degree minus one. Under the inclusion into $\SmlCyc\,S^4$, it maps onto its quotient by the ideal generated by $\eta_8$ (see below)~\cite[Thm.~3.1, Lem.~B.1]{GSS:Borcherds}.

Thus all massless IIA flux species arise from just two generators---D6- and NS5-brane charge---as iterated brackets: $\phi_{2k+1} := [\eta_2,[\eta_2,\cdots[\eta_2,\phi_1]]]$ ($k$-fold) is the coefficient of the RR flux $F_{2k+2}$; $\eta_6 := [\phi_3,\phi_3]$ that of $H_7$; $\eta_8 := [\eta_2,\eta_6]$ that of the dual-dilaton flux $H_9$; $\eta^A_{10} := [\eta_2,\eta_8]$ and $\eta^B_{10} := [\phi_3,\phi_7]$ those of two 11-form fluxes; and so on. With $F = \sum_k F_{2k+2}\phi_{2k+1} + H_3\eta_2 + H_7\eta_6 + H_9\eta_8 + \cdots$, the Maurer--Cartan equation $\dd F = \frac12[F,F]$ reproduces the entire IIA Borcherds hierarchy of Bianchi identities, Eq.~(\ref{eq:hierarchy}) below at $F_0 = 0$.

Two physical consequences stand out. First, minimal cyclic 4-Cohomotopy (the cohomology theory classified by $\MinCyc\,S^4$) \emph{quantizes the dual-dilaton charge}: $\pi_9(\MinCyc\,S^4)$ has a free summand dual to $H_9$ (absent for $\SmlCyc\,S^4$), so that, e.g., $\int_{S^9}H_9$ is quantized when the lower fluxes vanish. In general, quantization applies to the closed Page-type combination $\widehat{H}_9 = H_9 - B_2H_7 - \tfrac12 C_3\widetilde{F}_6 + \tfrac32 C_1\widetilde{F}_8$, with local potentials $\dd B_2 = H_3$, $\dd C_1 = F_2$, $\dd C_3 = F_4 - B_2F_2$ and $\widetilde F := e^{-B_2}F$~\cite[Rem.~3.2]{GSS:Borcherds}. This charge is the IIA analog of the D-instanton charge dual to the IIB axion. Second, the \emph{higher Borcherds stages acquire a physical role}: on 9-dimensional space $X^9$, all flux forms beyond $H_9$ vanish, but the corresponding generators of $\bor^+_{\IIA}$ still shape the higher homotopy groups of $\Map(X^9,\MinCyc\,S^4)$, which encode the higher large gauge transformations and higher global symmetries of the globally completed theory.

\textit{Massive deformation.}---By Eq.~(\ref{eq:wedge}), $\MinCyc\,S^4$ arises from $BS^1$ by attaching a 3-cell $D^3$ along the \emph{trivial} map $S^2\to BS^1$. Here $S^2$ bounds the 3-ball of nondegenerate circles, the circle bundle over it is formed by these circles themselves, and this bundle is trivial because the circles collapse to the degenerate one. Once the collapsed M-circle is excised, the circles over this asymptotic 2-sphere may form a circle bundle of any Chern number $m\in\Z$. This leads to the spaces
\begin{equation}
  \label{eq:massive}
  \begin{aligned}
    \MinCyc_m S^4 &:= D^3\cup_m BS^1,
    \\
    \mMinCyc\,S^4 &:= \textstyle\coprod_{m\in\Z}\MinCyc_m S^4,
  \end{aligned}
\end{equation}
where $D^3$ is attached along a map $S^2\to BS^1$ of degree $m$~\cite[\S3.2]{GSS:Borcherds}. Algebraically, adjoining to $\bor^+_{\IIA}$ an element $\phi_{-1}$ of degree $-1$ with
\begin{equation}
  \label{eq:massiveBorcherds}
  [\eta_2,\phi_{-1}] = \phi_1,
  \qquad
  [\phi_{-1},\phi_1] = 0 = [\phi_{-1},\phi_{-1}]
\end{equation}
yields the \emph{massive IIA Borcherds algebra} $\bor^+_{\mIIA}\simeq\R\,\phi_{-1}\ltimes\bor^+_{\IIA}$, an incarnation of the Romans deformation in the spirit of Refs.~\cite{Lavrinenko:1999,GHP:2014,HowePalmkvist:2015}.

\emph{Result 2}~\cite[Thm.~3.3]{GSS:Borcherds}. The Whitehead dg-Lie algebra of the massive minimal cyclification is the massive IIA Borcherds algebra, $\lie(\mMinCyc\,S^4)\simeq\bor^+_{\mIIA}$, with the Romans mass $F_0$, dual to $\phi_{-1}$, given by the component label $m$.

\noindent(This relies on minimal Sullivan models for spaces with $\Z$-labeled components, developed in Ref.~\cite[App.~A.2]{GSS:Borcherds}.) The Maurer--Cartan equation for $F + F_0\,\phi_{-1}$ yields the complete massive IIA Borcherds hierarchy (Romans-mass terms highlighted):
\begin{equation}
  \label{eq:hierarchy}
  \begin{aligned}
    \dd F_0 &= 0,\quad \dd H_3 = 0,\quad \dd F_2 = \mass{F_0H_3},
    \\
    \dd F_{2k} &= H_3F_{2k-2}\qquad (k\geq 2),
    \\
    \dd H_7 &= \tfrac12F_4F_4 - F_2F_6 \mass{\,+\,F_0F_8},
    \\
    \dd H_9 &= H_3H_7 + \tfrac12F_4F_6 - \tfrac32F_2F_8 \mass{\,+\,\tfrac52F_0F_{10}},
    \\
    \dd H^A_{11} &= H_3H_9 - \tfrac32F_2F_{10} + \tfrac14F_6F_6 \mass{\,+\,4F_0F_{12}},
    \\
    \dd H^B_{11} &= F_4F_8 - F_2F_{10} - \tfrac12F_6F_6 \mass{\,+\,F_0F_{12}},
    \;\;\ldots
  \end{aligned}
\end{equation}
Only the single relation $[\eta_2,\phi_{-1}] = \phi_1$, encoding $\dd F_2 = F_0H_3$, is imposed; all further Romans-mass terms, with their coefficients $1,\tfrac52,4,1,\ldots$, are then forced by the derivation property of $[\phi_{-1},-]$~\cite[Prop.~2.6]{GSS:Borcherds}. The Romans mass is automatically integer-quantized, being the label $m\in\pi_0(\mMinCyc\,S^4)\simeq\Z$ of connected components, with D8-branes separating regions of different $m$~\cite{Bergshoeff:1996}. The relation of massive IIA to 11D has remained elusive, despite several proposals~\cite{BLO:1998,Hull:1998,AdamsEvslin:2003,BergmanVaradarajan:2005}; here the Romans mass emerges as the twisting of the family of M-circles around the excised degenerate circle.

\begin{table}[t]
  \caption{Flux species reproduced, with their correct Bianchi identities, by the flux quantization laws discussed here: twisted K-theory $\mathrm{KU}_{\mathrm{tw}}$, with classifying space $(\BU\!\times\!\Z)\sslash\BUone$, and the plain, small, minimal, and massive minimal cyclifications of $S^4$. Sources in parentheses. ``Tower'' refers to the higher Borcherds stages $F_{\geq10}$, $H_{\geq 11}$.}
  \label{tab:comparison}
  \begin{ruledtabular}
  \begin{tabular}{lcccccc}
    & $F_2,H_3,$ & $H_7$ & $F_8$ & $H_9$ & & $F_0$ \\
    $\cA$ & $F_4,F_6$ & (NS1) & (D0) & (dual dil.) & tower & (D8) \\
    \hline
    $\mathrm{KU}_{\mathrm{tw}}$ & \checkmark & -- & \checkmark & -- & RR only & \checkmark \\
    $\Cyc\,S^4$ & \checkmark & \checkmark & -- & -- & -- & -- \\
    $\SmlCyc\,S^4$ & \checkmark & \checkmark & \checkmark & -- & partial & -- \\
    $\MinCyc\,S^4$ & \checkmark & \checkmark & \checkmark & \checkmark & \checkmark & -- \\
    $\mMinCyc\,S^4$ & \checkmark & \checkmark & \checkmark & \checkmark & \checkmark & \checkmark \\
  \end{tabular}
  \end{ruledtabular}
\end{table}

\textit{Relation to K-theory.}---Hypothesis K is recovered as an abelian approximation:

\emph{Result 3}~\cite[Thm.~3.5]{GSS:Borcherds}. There is a cohomology operation, preserving the NS5-brane charge, from massive minimal cyclic 4-Cohomotopy to twisted K-theory,
\begin{equation}
  \label{eq:Psi}
  \begin{tikzcd}
  \Psi \,:\, \mMinCyc\,S^4
  \ar[r]
  &
  (\BU\times\Z)\sslash\BUone
  \mathrlap{\,,}
  \end{tikzcd}
\end{equation}
which
(i)~maps the Romans mass to the rank, $\mathrm{rk}(\Psi|_m) = m$;
(ii)~in the massless sector, equals half the restriction of the map $\Phi$ of Ref.~\cite{GSS:KfromM}, hence is the identity on D6- and D4-brane charges; and
(iii)~has, in the sector where the Romans mass and the D6- and NS5-brane charges vanish, the universal Chern character
\begin{equation}
  \label{eq:ch}
  \mathrm{ch}(\Psi) \,=\, \widetilde F_4 + \widetilde F_6 + \widetilde F_8 + \widetilde F_{10} + \cdots,
\end{equation}
where $\widetilde F_{2k} = (e^{-B_2}\sum_i F_{2i})_{2k}$ are the untwisted RR fluxes.

The proof~\cite[App.~B.2.2]{GSS:Borcherds} shows that $\Psi$ is rooted in the M-circle: restriction to $BS^1$ identifies the twisted K-theory of $BS^1\vee S^3$ with the reduced K-theory of $BS^1$, under which $\Psi|_0$ is the universal D6-brane charge $L-1$, with $L$ the complex line bundle associated with the M-circle bundle, while $\Psi|_m = m \pm (L-1)$ for $m\neq 0$.

Two lessons follow. First, minimal circle reduction removes the factor of 2 found in Ref.~\cite{GSS:KfromM}: Eq.~(\ref{eq:ch}) has unit coefficients, compared to $\widetilde F_4 + 2\widetilde F_6 + 2\widetilde F_8 + \cdots$ there~\cite[Thm.~3.22]{GSS:KfromM}, so that rational D-brane charges now match K-theory exactly. Second, the original motivation for Hypothesis K was that rational D-brane charge takes the form of a K-theoretic Chern character~\cite{GHM:1997,CheungYin:1998,MinasianMoore:1997}. By Eq.~(\ref{eq:ch}), this motivation cannot distinguish K-theory from massive minimal cyclic 4-Cohomotopy~\cite[Rem.~3.7]{GSS:Borcherds}. But only the latter also quantizes the string, dual-dilaton, and higher Borcherds charges (Table~\ref{tab:comparison})---which K-theory, being abelian, necessarily forgets---and only the latter descends, in the massless sector, from 11D. Direct tests of Hypothesis K beyond this rational level have been possible only in simple examples and remain inconclusive~\cite{FredenhagenQuella:2005}.

\begin{figure}[t]
  \centering
  \includegraphics[width=\columnwidth]
    {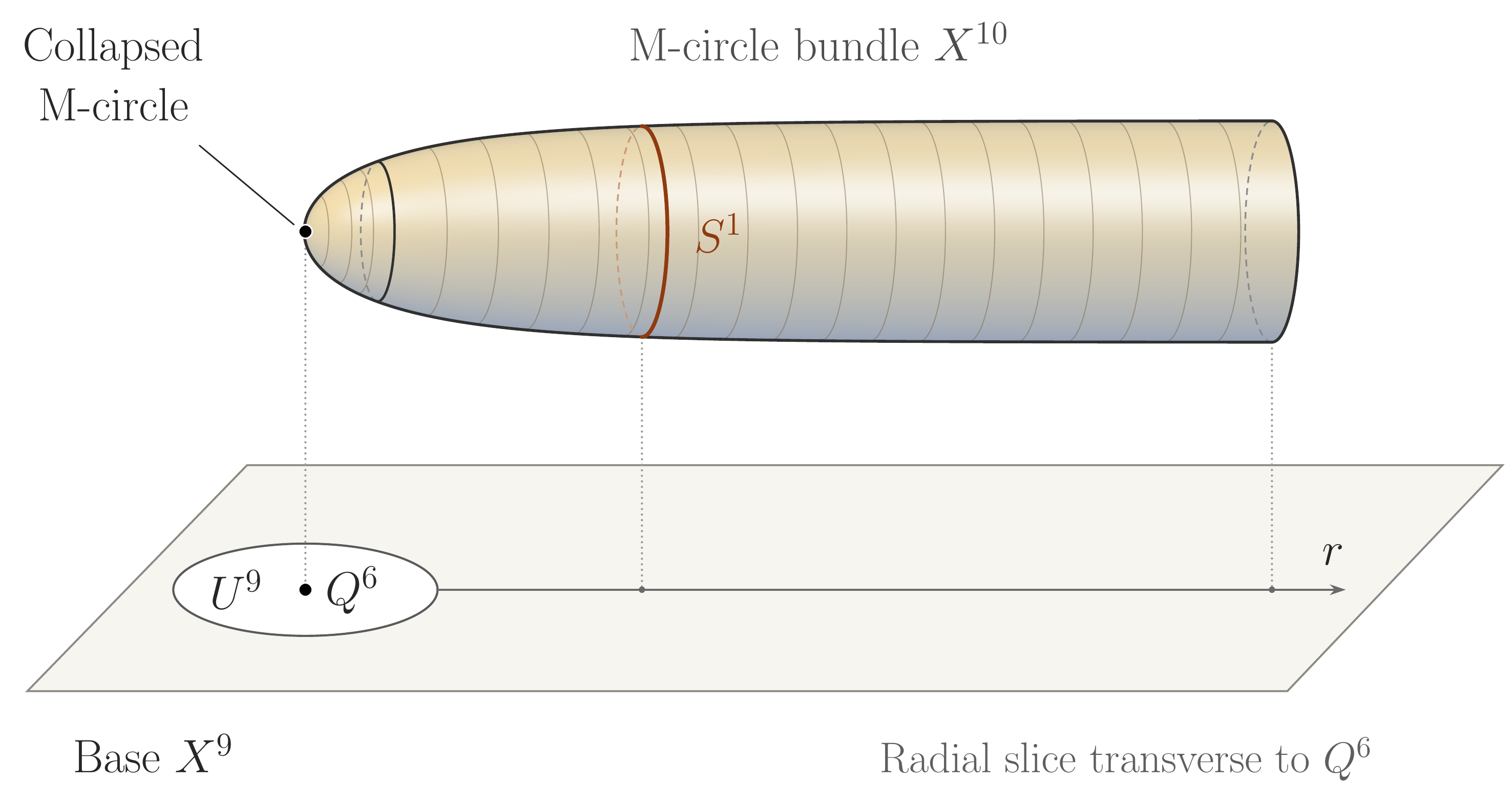}
  \caption{The topology encoded by maps into $D^3\cup_m BS^1$ (from Ref.~\cite{GSS:Borcherds}, after Ref.~\cite{AcharyaGukov:2004}): away from the D6-brane locus $Q^6\subset X^9$, with tubular neighborhood $U^9$, space carries an M-circle bundle $X^{10}$ whose Chern number $m$ on the linking 2-spheres is the D6-brane charge; over $Q^6$ the M-circle collapses, as for the 11D Kaluza--Klein monopole.}
  \label{fig:kk}
\end{figure}

\textit{D6-branes and cobordism.}---The cell structure $\MinCyc_m S^4 = D^3\cup_m BS^1$ of Eq.~(\ref{eq:massive}) has a geometric reading via the Pontryagin--Thom construction~\cite{Pontryagin:1959}. A map $s\inlinetikzcd{c: X^9 \ar[r] \& D^3\cup_m B S^1}$ encodes
(i)~the codimension-3 locus $Q^6 := c^{-1}(0)\subset X^9$, the preimage of the center of the 3-cell, with a framed tubular neighborhood $U^9\simeq Q^6\times D^3$, and
(ii)~on the complement $X^9\setminus U^9$, an M-circle bundle $X^{10}$ (classified by the map to $BS^1$) whose restriction to the linking 2-spheres around $Q^6$ has Chern number $m$.
This is precisely the topology of D6-branes lifted to Kaluza--Klein monopoles~\cite{Townsend:1995} (Fig.~\ref{fig:kk}): away from $Q^6$, 11D space is an M-circle bundle carrying D6-brane charge $m$ on the linking spheres, while over $Q^6$ the M-circle collapses, so that the brane locus remains part of a smooth 11D space~\cite{Sen:1997}. Homotopy classes of such maps correspond to suitable cobordism classes of these data, by a direct variant of Pontryagin's theorem~\cite[\S4.2]{GSS:Borcherds}. Thus, at the level of charges and higher symmetries, the global completion of massive IIA obtained here is a theory of D6-branes/KK-monopoles subject to cobordism---consistent with D6-brane charge being the root of the comparison map $\Psi$. In particular, D6-brane charge is measured on linking spheres without deleting the brane locus from spacetime, which in K-theory requires extra care~\cite{MooreWitten:2000,BGK:2001,MMS:2001}.

\textit{Outlook.}---Massive minimal cyclic 4-Cohomotopy thus provides a global completion of massive type IIA supergravity that is compatible with M-theory in the massless sector, quantizes the entire massive IIA Borcherds hierarchy, and has twisted K-theory as its abelian approximation. Beyond dual-dilaton quantization, it predicts torsion brane charges, visible in the torsion of $\pi_\bullet(\MinCyc\,S^4)$~\cite[Prop.~2.9]{GSS:Borcherds}, and higher global symmetries that differ markedly from those of twisted K-theory---both offering further tests. Open directions include the tangential twist of Hypothesis H, which implements the half-integral shift of $G_4$~\cite{Witten:1997,FSS:2020}; the comparison of partition functions in the spirit of Refs.~\cite{DMW:2000,DMW:2003}; and the extension to type IIB via T-duality.

\begin{acknowledgments}
This work was funded by \textit{Tamkeen UAE} under the Abu Dhabi Research Institute Grant \texttt{CG008}.  
\end{acknowledgments}

\noindent
\textit{Data availability.}---No data were created or analyzed in this study.

\bibliography{refs}

@misc{GSS:KfromM,
  author        = {Golub, Nikita and Sati, Hisham and Schreiber, Urs},
  title         = {On the Derivation of Twisted {K}-Theory from {M}-Theory},
  year          = {2026},
  eprint        = {2609.36048},
  archivePrefix = {arXiv},
  primaryClass  = {hep-th},
}

@misc{GSS:Borcherds,
  author        = {Golub, Nikita and Sati, Hisham and Schreiber, Urs},
  title         = {{Flux-Quantized Massive Type IIA Borcherds Hierarchy
                   and D6-Cobordism}},
  year          = {2026},
  month         = {11},
  eprint        = {2611.41736},
  archivePrefix = {arXiv},
  primaryClass  = {hep-th},
}

@article{Dirac:1931,
  author  = {Dirac, P. A. M.},
  title   = {Quantised Singularities in the Electromagnetic Field},
  journal = {Proc. R. Soc. Lond. A},
  volume  = {133},
  number  = {821},
  pages   = {60--72},
  year    = {1931},
  doi     = {10.1098/rspa.1931.0130},
}

@article{Alvarez:1985,
  author  = {Alvarez, Orlando},
  title   = {Topological Quantization and Cohomology},
  journal = {Commun. Math. Phys.},
  volume  = {100},
  number  = {2},
  pages   = {279--309},
  year    = {1985},
  doi     = {10.1007/BF01212452},
}

@article{Freed:2002,
  author        = {Freed, Daniel S.},
  title         = {Dirac Charge Quantization and Generalized Differential
                   Cohomology},
  journal       = {Surv. Differ. Geom.},
  volume        = {7},
  pages         = {129--194},
  year          = {2002},
  doi           = {10.4310/SDG.2002.v7.n1.a6},
  eprint        = {hep-th/0011220},
  archivePrefix = {arXiv},
}

@incollection{SS:FluxQuantization,
  author        = {Sati, Hisham and Schreiber, Urs},
  title         = {Flux Quantization},
  booktitle     = {Encyclopedia of Mathematical Physics},
  editor        = {Szabo, Richard and Bojowald, Martin},
  edition       = {2nd},
  volume        = {4},
  pages         = {281--324},
  publisher     = {Academic Press},
  year          = {2025},
  doi           = {10.1016/B978-0-323-95703-8.00078-1},
  eprint        = {2402.18473},
  archivePrefix = {arXiv},
  primaryClass  = {hep-th},
}

@article{SS:PhaseSpace,
  author        = {Sati, Hisham and Schreiber, Urs},
  title         = {Flux Quantization on Phase Space},
  journal       = {Ann. Henri Poincar{\'e}},
  volume        = {26},
  pages         = {895--919},
  year          = {2024},
  doi           = {10.1007/s00023-024-01438-x},
  eprint        = {2312.12517},
  archivePrefix = {arXiv},
  primaryClass  = {hep-th},
}

@article{SS:HigherGauge,
  author        = {Sati, Hisham and Schreiber, Urs},
  title         = {Higher Gauge Theory via Differential Nonabelian Cohomology},
  journal       = {Lett. Math. Phys.},
  year          = {2026},
  eprint        = {2606.12534},
  archivePrefix = {arXiv},
  primaryClass  = {hep-th},
}

@book{FSS:CharacterMap,
  author    = {Fiorenza, Domenico and Sati, Hisham and Schreiber, Urs},
  title     = {The Character Map in Non-abelian Cohomology: Twisted,
               Differential, and Generalized},
  publisher = {World Scientific},
  address   = {Singapore},
  year      = {2023},
  doi       = {10.1142/13422},
}

@book{FHT:2000,
  author    = {F{\'e}lix, Yves and Halperin, Stephen and Thomas, Jean-Claude},
  title     = {Rational Homotopy Theory},
  series    = {Graduate Texts in Mathematics},
  volume    = {205},
  publisher = {Springer},
  address   = {New York},
  year      = {2000},
  doi       = {10.1007/978-1-4613-0105-9},
}

@article{GKSW:2015,
  author        = {Gaiotto, Davide and Kapustin, Anton and Seiberg, Nathan
                   and Willett, Brian},
  title         = {Generalized Global Symmetries},
  journal       = {J. High Energy Phys.},
  volume        = {2015},
  number        = {2},
  pages         = {172},
  year          = {2015},
  doi           = {10.1007/JHEP02(2015)172},
  eprint        = {1412.5148},
  archivePrefix = {arXiv},
  primaryClass  = {hep-th},
}

@misc{AKL:2026,
  author        = {Alfonsi, Luigi and Kim, Hyungrok and Luciani, W. G. A.},
  title         = {Generalised Symmetries and Swampland-Type Constraints
                   from Charge Quantisation via Rational Homotopy Theory},
  year          = {2026},
  doi           = {10.48550/arXiv.2604.22656},
  eprint        = {2604.22656},
  archivePrefix = {arXiv},
  primaryClass  = {hep-th},
}

@misc{PerezLona:2026,
  author        = {Perez-Lona, Adrian},
  title         = {Magnetic Higher-Form Symmetries as Dual Fundamental
                   $\infty$-Groupoids},
  year          = {2026},
  eprint        = {2610.03865},
  archivePrefix = {arXiv},
  primaryClass  = {hep-th},
}

@article{MinasianMoore:1997,
  author        = {Minasian, Ruben and Moore, Gregory},
  title         = {{K}-theory and {R}amond-{R}amond charge},
  journal       = {J. High Energy Phys.},
  volume        = {1997},
  number        = {11},
  pages         = {002},
  year          = {1997},
  doi           = {10.1088/1126-6708/1997/11/002},
  eprint        = {hep-th/9710230},
  archivePrefix = {arXiv},
}

@article{Witten:1998,
  author        = {Witten, Edward},
  title         = {{D}-branes and {K}-theory},
  journal       = {J. High Energy Phys.},
  volume        = {1998},
  number        = {12},
  pages         = {019},
  year          = {1998},
  doi           = {10.1088/1126-6708/1998/12/019},
  eprint        = {hep-th/9810188},
  archivePrefix = {arXiv},
}

@article{FreedWitten:1999,
  author        = {Freed, Daniel S. and Witten, Edward},
  title         = {Anomalies in String Theory with {D}-Branes},
  journal       = {Asian J. Math.},
  volume        = {3},
  number        = {4},
  pages         = {819--852},
  year          = {1999},
  doi           = {10.4310/AJM.1999.v3.n4.a6},
  eprint        = {hep-th/9907189},
  archivePrefix = {arXiv},
}

@article{MooreWitten:2000,
  author        = {Moore, Gregory and Witten, Edward},
  title         = {Self-Duality, {R}amond-{R}amond Fields, and {K}-Theory},
  journal       = {J. High Energy Phys.},
  volume        = {2000},
  number        = {5},
  pages         = {032},
  year          = {2000},
  doi           = {10.1088/1126-6708/2000/05/032},
  eprint        = {hep-th/9912279},
  archivePrefix = {arXiv},
}

@article{FreedHopkins:2000,
  author        = {Freed, Daniel S. and Hopkins, Michael J.},
  title         = {On {R}amond-{R}amond fields and {K}-theory},
  journal       = {J. High Energy Phys.},
  volume        = {2000},
  number        = {5},
  pages         = {044},
  year          = {2000},
  doi           = {10.1088/1126-6708/2000/05/044},
  eprint        = {hep-th/0002027},
  archivePrefix = {arXiv},
}

@article{BouwknegtMathai:2000,
  author        = {Bouwknegt, Peter and Mathai, Varghese},
  title         = {{D}-branes, {B}-fields and twisted {K}-theory},
  journal       = {J. High Energy Phys.},
  volume        = {2000},
  number        = {3},
  pages         = {007},
  year          = {2000},
  doi           = {10.1088/1126-6708/2000/03/007},
  eprint        = {hep-th/0002023},
  archivePrefix = {arXiv},
}

@misc{DMW:2000,
  author        = {Diaconescu, Duiliu-Emanuel and Moore, Gregory W. and
                   Witten, Edward},
  title         = {A Derivation of {K}-Theory from {M}-Theory},
  year          = {2000},
  eprint        = {hep-th/0005091},
  archivePrefix = {arXiv},
}

@article{DMW:2003,
  author        = {Diaconescu, Duiliu-Emanuel and Moore, Gregory W. and
                   Witten, Edward},
  title         = {${E}_8$ Gauge Theory, and a Derivation of {K}-Theory from
                   {M}-Theory},
  journal       = {Adv. Theor. Math. Phys.},
  volume        = {6},
  pages         = {1031--1134},
  year          = {2003},
  doi           = {10.4310/ATMP.2002.v6.n6.a2},
  eprint        = {hep-th/0005090},
  archivePrefix = {arXiv},
}

@article{GHM:1997,
  author        = {Green, Michael B. and Harvey, Jeffrey A. and Moore, Gregory W.},
  title         = {{I}-brane inflow and anomalous couplings on {D}-branes},
  journal       = {Class. Quant. Grav.},
  volume        = {14},
  pages         = {47--52},
  year          = {1997},
  doi           = {10.1088/0264-9381/14/1/008},
  eprint        = {hep-th/9605033},
  archivePrefix = {arXiv},
}

@article{CheungYin:1998,
  author        = {Cheung, Yeuk-Kwan E. and Yin, Zheng},
  title         = {Anomalies, Branes, and Currents},
  journal       = {Nucl. Phys. B},
  volume        = {517},
  pages         = {69--91},
  year          = {1998},
  doi           = {10.1016/S0550-3213(98)00115-1},
  eprint        = {hep-th/9710206},
  archivePrefix = {arXiv},
}

@article{FredenhagenQuella:2005,
  author        = {Fredenhagen, Stefan and Quella, Thomas},
  title         = {Generalised permutation branes},
  journal       = {J. High Energy Phys.},
  volume        = {2005},
  number        = {11},
  pages         = {004},
  year          = {2005},
  doi           = {10.1088/1126-6708/2005/11/004},
  eprint        = {hep-th/0509153},
  archivePrefix = {arXiv},
}

@article{MMS:2001,
  author        = {Maldacena, Juan M. and Moore, Gregory W. and Seiberg, Nathan},
  title         = {{D}-brane charges in five-brane backgrounds},
  journal       = {J. High Energy Phys.},
  volume        = {2001},
  number        = {10},
  pages         = {005},
  year          = {2001},
  doi           = {10.1088/1126-6708/2001/10/005},
  eprint        = {hep-th/0108152},
  archivePrefix = {arXiv},
}

@article{BGK:2001,
  author        = {Bergman, Oren and Gimon, Eric and Kol, Barak},
  title         = {Strings on Orbifold Lines},
  journal       = {J. High Energy Phys.},
  volume        = {2001},
  number        = {5},
  pages         = {019},
  year          = {2001},
  doi           = {10.1088/1126-6708/2001/05/019},
  eprint        = {hep-th/0102095},
  archivePrefix = {arXiv},
}

@book{Ortin:2015,
  author    = {Ort{\'i}n, Tom{\'a}s},
  title     = {Gravity and Strings},
  edition   = {2nd},
  publisher = {Cambridge University Press},
  address   = {Cambridge},
  year      = {2015},
  doi       = {10.1017/CBO9781139019750},
}

@article{Romans:1986,
  author  = {Romans, L. J.},
  title   = {Massive {$N=2a$} supergravity in ten dimensions},
  journal = {Phys. Lett. B},
  volume  = {169},
  number  = {4},
  pages   = {374--380},
  year    = {1986},
  doi     = {10.1016/0370-2693(86)90375-8},
}

@article{Bergshoeff:1996,
  author        = {Bergshoeff, E. and de Roo, M. and Green, M. B. and
                   Papadopoulos, G. and Townsend, P. K.},
  title         = {Duality of Type {II} 7-branes and 8-branes},
  journal       = {Nucl. Phys. B},
  volume        = {470},
  pages         = {113--135},
  year          = {1996},
  doi           = {10.1016/0550-3213(96)00171-X},
  eprint        = {hep-th/9601150},
  archivePrefix = {arXiv},
}

@article{HJP:2002,
  author        = {Henry-Labord{\`e}re, Pierre and Julia, Bernard and
                   Paulot, Louis},
  title         = {{B}orcherds symmetries in {M}-theory},
  journal       = {J. High Energy Phys.},
  volume        = {2002},
  number        = {4},
  pages         = {049},
  year          = {2002},
  doi           = {10.1088/1126-6708/2002/04/049},
  eprint        = {hep-th/0203070},
  archivePrefix = {arXiv},
}

@article{GreitzHowe:2011,
  author        = {Greitz, Jesper and Howe, Paul S.},
  title         = {Maximal supergravity in {$D=10$}: forms, {B}orcherds
                   algebras and superspace cohomology},
  journal       = {J. High Energy Phys.},
  volume        = {2011},
  number        = {8},
  pages         = {146},
  year          = {2011},
  doi           = {10.1007/JHEP08(2011)146},
  eprint        = {1103.5053},
  archivePrefix = {arXiv},
  primaryClass  = {hep-th},
}

@article{HJL:2012,
  author        = {Henneaux, Marc and Julia, Bernard L. and Levie, J{\'e}r{\^o}me},
  title         = {{$E_{11}$}, {B}orcherds algebras and maximal supergravity},
  journal       = {J. High Energy Phys.},
  volume        = {2012},
  number        = {4},
  pages         = {078},
  year          = {2012},
  doi           = {10.1007/JHEP04(2012)078},
  eprint        = {1007.5241},
  archivePrefix = {arXiv},
  primaryClass  = {hep-th},
}

@article{HowePalmkvist:2015,
  author        = {Howe, Paul and Palmkvist, Jakob},
  title         = {Forms and algebras in (half-)maximal supergravity theories},
  journal       = {J. High Energy Phys.},
  volume        = {2015},
  number        = {5},
  pages         = {032},
  year          = {2015},
  doi           = {10.1007/JHEP05(2015)032},
  eprint        = {1503.00015},
  archivePrefix = {arXiv},
  primaryClass  = {hep-th},
}

@article{GHP:2014,
  author        = {Greitz, Jesper and Howe, Paul and Palmkvist, Jakob},
  title         = {The tensor hierarchy simplified},
  journal       = {Class. Quant. Grav.},
  volume        = {31},
  number        = {8},
  pages         = {087001},
  year          = {2014},
  doi           = {10.1088/0264-9381/31/8/087001},
  eprint        = {1308.4972},
  archivePrefix = {arXiv},
  primaryClass  = {hep-th},
}

@article{Lavrinenko:1999,
  author        = {Lavrinenko, I. V. and L{\"u}, H. and Pope, C. N. and
                   Stelle, K. S.},
  title         = {Superdualities, brane tensions and massive {IIA}/{IIB} duality},
  journal       = {Nucl. Phys. B},
  volume        = {555},
  pages         = {201--227},
  year          = {1999},
  doi           = {10.1016/S0550-3213(99)00307-7},
  eprint        = {hep-th/9903057},
  archivePrefix = {arXiv},
}

@article{BLO:1998,
  author        = {Bergshoeff, Eric and Lozano, Yolanda and Ort{\'i}n, Tom{\'a}s},
  title         = {Massive Branes},
  journal       = {Nucl. Phys. B},
  volume        = {518},
  pages         = {363--423},
  year          = {1998},
  doi           = {10.1016/S0550-3213(98)00045-5},
  eprint        = {hep-th/9712115},
  archivePrefix = {arXiv},
}

@article{Hull:1998,
  author        = {Hull, C. M.},
  title         = {Massive String Theories from {M}-Theory and {F}-Theory},
  journal       = {J. High Energy Phys.},
  volume        = {1998},
  number        = {11},
  pages         = {027},
  year          = {1998},
  doi           = {10.1088/1126-6708/1998/11/027},
  eprint        = {hep-th/9811021},
  archivePrefix = {arXiv},
}

@article{AdamsEvslin:2003,
  author        = {Adams, Allan and Evslin, Jarah},
  title         = {The Loop Group of {$E_8$} and {K}-Theory from 11d},
  journal       = {J. High Energy Phys.},
  volume        = {2003},
  number        = {2},
  pages         = {029},
  year          = {2003},
  doi           = {10.1088/1126-6708/2003/02/029},
  eprint        = {hep-th/0203218},
  archivePrefix = {arXiv},
}

@article{BergmanVaradarajan:2005,
  author        = {Bergman, Aaron and Varadarajan, Uday},
  title         = {Loop groups, {K}aluza-{K}lein reduction and {M}-theory},
  journal       = {J. High Energy Phys.},
  volume        = {2005},
  number        = {6},
  pages         = {043},
  year          = {2005},
  doi           = {10.1088/1126-6708/2005/06/043},
  eprint        = {hep-th/0406218},
  archivePrefix = {arXiv},
}

@article{Witten:1995,
  author        = {Witten, Edward},
  title         = {String theory dynamics in various dimensions},
  journal       = {Nucl. Phys. B},
  volume        = {443},
  pages         = {85--126},
  year          = {1995},
  doi           = {10.1016/0550-3213(95)00158-O},
  eprint        = {hep-th/9503124},
  archivePrefix = {arXiv},
}

@article{Townsend:1996,
  author        = {Townsend, P. K.},
  title         = {{D}-branes from {M}-branes},
  journal       = {Phys. Lett. B},
  volume        = {373},
  pages         = {68--75},
  year          = {1996},
  doi           = {10.1016/0370-2693(96)00104-9},
  eprint        = {hep-th/9512062},
  archivePrefix = {arXiv},
}

@article{Townsend:1995,
  author        = {Townsend, P. K.},
  title         = {The eleven-dimensional supermembrane revisited},
  journal       = {Phys. Lett. B},
  volume        = {350},
  pages         = {184--187},
  year          = {1995},
  doi           = {10.1016/0370-2693(95)00397-4},
  eprint        = {hep-th/9501068},
  archivePrefix = {arXiv},
}

@article{Sen:1997,
  author        = {Sen, Ashoke},
  title         = {A Note on Enhanced Gauge Symmetries in {M}- and String Theory},
  journal       = {J. High Energy Phys.},
  volume        = {1997},
  number        = {9},
  pages         = {001},
  year          = {1997},
  doi           = {10.1088/1126-6708/1997/09/001},
  eprint        = {hep-th/9707123},
  archivePrefix = {arXiv},
}

@article{AcharyaGukov:2004,
  author        = {Acharya, Bobby and Gukov, Sergei},
  title         = {{M} theory and Singularities of Exceptional Holonomy Manifolds},
  journal       = {Phys. Rept.},
  volume        = {392},
  pages         = {121--189},
  year          = {2004},
  doi           = {10.1016/j.physrep.2003.10.017},
  eprint        = {hep-th/0409191},
  archivePrefix = {arXiv},
}

@article{Witten:1997,
  author        = {Witten, Edward},
  title         = {On Flux Quantization in {M}-Theory and the Effective Action},
  journal       = {J. Geom. Phys.},
  volume        = {22},
  number        = {1},
  pages         = {1--13},
  year          = {1997},
  doi           = {10.1016/S0393-0440(96)00042-3},
  eprint        = {hep-th/9609122},
  archivePrefix = {arXiv},
}

@article{Sati:2018,
  author        = {Sati, Hisham},
  title         = {Framed {M}-branes, corners, and topological invariants},
  journal       = {J. Math. Phys.},
  volume        = {59},
  number        = {6},
  pages         = {062304},
  year          = {2018},
  doi           = {10.1063/1.5007185},
  eprint        = {1310.1060},
  archivePrefix = {arXiv},
  primaryClass  = {hep-th},
}

@article{FSS:2020,
  author        = {Fiorenza, Domenico and Sati, Hisham and Schreiber, Urs},
  title         = {Twisted {C}ohomotopy Implies {M}-Theory Anomaly Cancellation
                   on 8-Manifolds},
  journal       = {Commun. Math. Phys.},
  volume        = {377},
  number        = {3},
  pages         = {1961--2025},
  year          = {2020},
  doi           = {10.1007/s00220-020-03707-2},
  eprint        = {1904.10207},
  archivePrefix = {arXiv},
  primaryClass  = {hep-th},
}

@article{FSS:2021,
  author        = {Fiorenza, Domenico and Sati, Hisham and Schreiber, Urs},
  title         = {Twisted {C}ohomotopy Implies Level Quantization of the Full
                   6d {W}ess-{Z}umino Term of the {M5}-Brane},
  journal       = {Commun. Math. Phys.},
  volume        = {384},
  pages         = {403--432},
  year          = {2021},
  doi           = {10.1007/s00220-021-03951-0},
  eprint        = {1906.07417},
  archivePrefix = {arXiv},
  primaryClass  = {hep-th},
}

@article{SS:MF,
  author        = {Sati, Hisham and Schreiber, Urs},
  title         = {{M/F}-theory as {M}f-theory},
  journal       = {Rev. Math. Phys.},
  volume        = {35},
  pages         = {2350028},
  year          = {2023},
  doi           = {10.1142/S0129055X23500289},
  eprint        = {2103.01877},
  archivePrefix = {arXiv},
  primaryClass  = {hep-th},
}

@article{FSS:2017,
  author        = {Fiorenza, Domenico and Sati, Hisham and Schreiber, Urs},
  title         = {Rational sphere valued supercocycles in {M}-theory and
                   type {IIA} string theory},
  journal       = {J. Geom. Phys.},
  volume        = {114},
  pages         = {91--108},
  year          = {2017},
  doi           = {10.1016/j.geomphys.2016.11.024},
  eprint        = {1606.03206},
  archivePrefix = {arXiv},
  primaryClass  = {hep-th},
}

@article{BSS:2019,
  author        = {Braunack-Mayer, Vincent and Sati, Hisham and Schreiber, Urs},
  title         = {Gauge enhancement of Super {M}-Branes via rational
                   parameterized stable homotopy theory},
  journal       = {Commun. Math. Phys.},
  volume        = {371},
  pages         = {197--265},
  year          = {2019},
  doi           = {10.1007/s00220-019-03441-4},
  eprint        = {1806.01115},
  archivePrefix = {arXiv},
  primaryClass  = {hep-th},
}

@article{SS:CycOrbifolds,
  author        = {Sati, Hisham and Schreiber, Urs},
  title         = {Cyclification of Orbifolds},
  journal       = {Commun. Math. Phys.},
  volume        = {405},
  pages         = {67},
  year          = {2024},
  doi           = {10.1007/s00220-023-04929-w},
  eprint        = {2212.13836},
  archivePrefix = {arXiv},
  primaryClass  = {math.AT},
}

@misc{GS:2026,
  author        = {Giotopoulos, Grigorios and Sati, Hisham},
  title         = {Flux Quantization on 10{D} Type {IIA} Superspace via
                   Cyclification from 11{D}},
  year          = {2026},
  eprint        = {2606.16857},
  archivePrefix = {arXiv},
  primaryClass  = {hep-th},
}

@article{Ziller:1977,
  author  = {Ziller, Wolfgang},
  title   = {The free loop space of globally symmetric spaces},
  journal = {Invent. Math.},
  volume  = {41},
  number  = {1},
  pages   = {1--22},
  year    = {1977},
  doi     = {10.1007/BF01390161},
}

@book{Klingenberg:1978,
  author    = {Klingenberg, Wilhelm},
  title     = {Lectures on Closed Geodesics},
  series    = {Grundlehren der mathematischen Wissenschaften},
  volume    = {230},
  publisher = {Springer},
  address   = {Berlin, Heidelberg},
  year      = {1978},
  doi       = {10.1007/978-3-642-61881-9},
}

@article{Pontryagin:1959,
  author  = {Pontrjagin, L. S.},
  title   = {Smooth Manifolds and Their Applications in Homotopy Theory},
  journal = {Amer. Math. Soc. Transl. Ser. 2},
  volume  = {11},
  year    = {1959},
  note    = {{R}ussian original: Trudy Mat. Inst. Steklov \textbf{45} (1955)},
}

\end{document}